\documentclass[prl,reprint]{revtex4-1}
\usepackage{amsmath}
\usepackage{amssymb}
\usepackage{bm}
\usepackage{graphicx}
\usepackage{color}
\usepackage{natbib}
\setcitestyle{numbers,square,comma}

\begin{document}

\title{The most probable model has the lowest entropy}

\author{Purushottam D. Dixit}
\thanks{Corresponding author: purushottam.dixit@yale.edu}
\affiliation{Department of Biomedical Engineering, Yale University, New Haven, CT}
\affiliation{Systems Biology Institute, Yale University, West Haven, CT}
\affiliation{Quantitative Biology Institute, Yale University, New Haven, CT}
\affiliation{Program in Physics, Engineering, and Biology, Yale University, New Haven, CT}

\author{Christopher W. Lynn}
\affiliation{Quantitative Biology Institute, Yale University, New Haven, CT}
\affiliation{Program in Physics, Engineering, and Biology, Yale University, New Haven, CT}
\affiliation{Department of Physics, Yale University, New Haven, CT}
\affiliation{Wu Tsai Institute, Yale University, New Haven, CT}

\begin{abstract}
The maximum entropy (Max Ent) principle builds probabilistic models from a chosen set of constraints but is silent about which constraints to choose. This gap is commonly bridged by heuristics, such as retaining only a subset of constraints. One principled alternative, the minimax entropy (MiniMax Ent) principle, selects among candidate Max Ent models the one with least entropy.  Yet its two nested operations, an inner maximization and an outer minimization of entropy, have been justified on separate grounds. We proceed from a single intuitive optimization: we maximize the probability that a model assigns to the observed dataset, and find that this procedure is equivalent to the MiniMax Ent principle.  The probability of the dataset is the reciprocal of the number of alternative datasets compatible with the model's constraints; minimizing the number of these alternatives strengthens the evidence for the observed dataset. This optimization converges to the MiniMax Ent principle in precisely the regime relevant for modeling complex systems: when the size of the state space vastly exceeds the number of samples, which, in turn, exceeds the number of constraints. The construction extends unchanged to continuous families of constraints. We illustrate our derivation using exact calculations on the Curie--Weiss model and tree-like Ising models inferred from neural recordings.
\end{abstract}

\maketitle

{\it Introduction.} In modern biophysics, data inhabit configuration spaces far larger than  realistic sampling can fill~\cite{cavagna2014bird,cocco2018inverse,meshulam2025statistical,richardson2025sampl}.  For example, with $N = 100$ binary units (neurons~\cite{meshulam2025statistical} or microbes~\cite{richardson2025sampl}), the state space comprises $\Omega = 2^N\approx 10^{30}$ configurations, probed at best by only $T \sim 10^{6}$--$10^{8} \ll \Omega$ samples.  Here,  the histogram over configurations is a sparse scattering of isolated counts and therefore cannot approximate the underlying distribution. Instead, we must  build a model, a distribution over the state space $\Omega$  from what the data can pin down.

What measured data {\it can} reliably estimate, are a few coarse-grained statistics, such as mean activities and pair correlations. These statistics converge as $T$ increases long before the full histogram does~\cite{nemenman2001entropy}. The maximum entropy (Max Ent) principle builds probabilistic models from such constraints by inferring the least biased distribution consistent with measured averages~\cite{jaynes1957information,shore1980axiomatic}. This distribution has the familiar Gibbs--Boltzmann form. The idea of maximizing entropy to impute probability distributions originates in statistical physics~\cite{gibbs1902elementary}, where fundamental conservation laws supply the constraints and the Max Ent distributions are the equilibrium ensembles. It is now widely used across the sciences as a general principle of inference from limited information~\cite{presse2013principles,ghosh2020maximum}.

A central conceptual difficulty in applying Max Ent to modern data is that the choice of constraints is not obvious, and Max Ent itself is silent on which ones to impose~\cite{presse2013principles,zhu1997minimax,carcamo2025minimax}. That choice nonetheless determines the model and therefore downstream predictions: constraining single-neuron firing rates yields statistically independent neurons, while constraining pairwise correlations yields an Ising model~\cite{meshulam2025statistical}. The usual remedies are heuristic. One may keep only the constraints that appear strongest~\cite{cocco2011adaptive,barrat2021sparse}. Or one may admit all candidate constraints but regularize their Lagrange multipliers~\cite{ganmor2011sparse,ekeberg2013improved}.  Notably, regularization pulls the model away from the measured averages, so the distribution no longer obeys the  constraints.  Neither of these remedies are rigorous.

One principled alternative is the minimax entropy (MiniMax Ent) principle, which selects among candidate Max Ent models the one of \emph{lowest} entropy~\cite{zhu1997minimax,carcamo2025minimax}. For each candidate set of constraints, MiniMax Ent first builds the Max Ent model, and then chooses the model with the lowest entropy.  However, these two nested operations have so far been justified on separate grounds. The inner maximization rests on combinatorial~\cite{jaynes1957information}, maximal ignorance~\cite{jaynes1957information}, or axiomatic arguments~\cite{shore1980axiomatic}. The outer minimization rests on appeals to Kullback--Leibler divergence~\cite{lynn2025exact}, likelihood~\cite{zhu1997minimax}, information~\cite{lynn2025exactly}, or description length~\cite{carcamo2025minimax}. With no unifying justification for the two opposing optimizations, it is unclear which of the two is fundamental.   A derivation from one unified optimization problem would fix both the origin and routes to generalization. In this work, we supply it. We show that both the outer minimization and the inner maximization follow from a single intuitive optimization: maximizing the probability that a model (a candidate set of constraints) assigns to the observed data.

{\it Counting datasets and minimax entropy.} We make this argument precise by counting datasets. Let $\mathcal{X} = \{1,\dots,\Omega\}$ be the state space. A dataset is a sequence of $T$ independently drawn states $x \in \mathcal{X}$, denoted $D^T = (x_1,\dots,x_T)$. We refer to the particular dataset that was actually observed in an experiment by $D^{T\star}$. In the absence of any information, we assume that all samples (and therefore all datasets of equal size) are equally likely to be observed, an assumption that can be easily relaxed by including a prior over the state space.  Every dataset defines an empirical histogram $q(D^T)$ that assigns probability $q_x = n_x/T$ to state $x$, where $n_x$ is the number of times the state $x$ occurs in the dataset. Notably, the map from datasets to histograms is degenerate; the same histogram can be realized by multiple datasets. Specifically, any histogram $q$ has the multiplicity $W(q) = T!/\prod_x (Tq_x)!$.

A candidate set of constraints $\mathcal C$ comprises averages of $d_{\mathcal C}$  features. The numerical values of the averages are directly computed from the data, $\bm{c}_{\mathcal C} = \tfrac1T\sum_t \bm{\phi}_{\mathcal C}(x_t)$, where $\bm\phi_\mathcal C:\mathcal{X}\to\mathbb{R}^{d_{\mathcal C}}$ collects the features specified by the constraint set $\mathcal C$. In addition to the observed dataset,  many other datasets may also compatible with the measured averages. The histograms compatible with these averages can be defined as $\mathcal{Q}_{\mathcal C} = \{q : \sum_x q_x\bm{\phi}_{\mathcal C}(x) = \bm{c}_{\mathcal C}\}$. Among the compatible histograms, the one of greatest entropy is the Max Ent model:
\begin{equation}
P_{\mathcal C} = \arg\max_{q\in\mathcal{Q}_{\mathcal C}}\mathcal{S}[q], \label{eq:maxent}
\end{equation}
where $\mathcal{S}[q] = -\sum_x q_x\ln q_x$. The Max Ent model takes the Gibbs form $P_{\mathcal C}(x)\propto\exp(-\bm\lambda_{\mathcal C}\!\cdot\!\bm\phi_{\mathcal C}(x))$, where the Lagrange multipliers $\bm\lambda_{\mathcal C}$ are computed such that the average features from the Max Ent distribution agree with the values $\bm{c}_{\mathcal C}$ measured from data.

Consider the probability that a set of constraints $\mathcal{C}$ assigns to a given dataset $D^T$. The set of datasets consistent with the measured constraints is given by $\Gamma_{\mathcal C} = \{D^T : q(D^T) \in \mathcal{Q}_{\mathcal C}\}$, such that $|\Gamma_{\mathcal C}| = \sum_{q\in\mathcal{Q}_{\mathcal C}} W(q)$ is the number of consistent datasets. Every dataset in $\Gamma_\mathcal C$ is equally likely, so the probability of each one is $\Pr(D^T \mid \mathcal{C}) = 1/|\Gamma_\mathcal C|$ for $D^T \in \Gamma_\mathcal C$ and $0$ otherwise.
Since the observed dataset $D^{T\star}$ is always in the consistent set $\Gamma_\mathcal C$, it is also assigned probability
\begin{equation}
\Pr(D^{T\star}\mid\mathcal{C}) = \frac{1}{|\Gamma_\mathcal C|}.
\label{eq:like}
\end{equation}

Choosing the set of constraints $\mathcal C$ to maximize this probability is equivalent to minimizing $|\Gamma_\mathcal C|$. Thus, the preferred constraints, which assign the maximum probability to the data, are the ones with the fewest alternative compatible datasets.

When samples outnumber states ($\Omega \ll T$), Stirling's approximation for factorials gives $W(q) \sim e^{T\mathcal{S}[q]}$.  In this case,  the sum defining $|\Gamma_\mathcal C|$ is dominated by its largest term, i.e., the histogram with the maximum entropy $P_\mathcal C$ (Eq.~\eqref{eq:maxent}):
\begin{equation}
|\Gamma_\mathcal C| = \sum_{q\in \mathcal Q_\mathcal C} W(q) \sim \max_{q\in\mathcal{Q}_\mathcal C} e^{T\mathcal{S}[q]} = e^{T\mathcal{S}[P_\mathcal C]}. \label{eq:count_h}
\end{equation}
Therefore, maximizing the likelihood of the data (Eq.~\eqref{eq:like}) picks the set of constraints $\mathcal C$ whose Max Ent model $P_\mathcal C$ has the least entropy among all candidate constraint sets:
\begin{align}
\arg\max_\mathcal C \Pr(D^{T\star}\mid\mathcal{C}) &= \arg\min_\mathcal C |\Gamma_\mathcal C| \nonumber
\\  &= \arg\min_\mathcal C \mathcal{S}[P_\mathcal C] \label{eq:minimax}
\\ &= \arg\min_\mathcal C \max_{q\in\mathcal{Q}_\mathcal C}\mathcal{S}[q]. \nonumber
\end{align}
This is precisely the MiniMax Ent principle: an inner maximization of entropy over the histograms compatible with each candidate set of constraints and an outer minimization over candidate sets.  Both operations, and their order, are consequences of maximizing the likelihood of observing the data.

The above rule selects the minimum entropy model and inverts a familiar reading of Max Ent.  For any given set of constraints, Max Ent selects the most probable distribution---the histogram with the largest $W(q)$---by \emph{maximizing} entropy. In contrast, when comparing across different sets of constraints, and therefore different models, the logic runs the other way. The probability a model assigns to the observed data is $1/|\Gamma_\mathcal C|$, and $|\Gamma_\mathcal C|\sim e^{T\mathcal{S}[P_\mathcal C]}$ counts the datasets consistent with the constraints. A model with lower entropy therefore admits  exponentially fewer competing counterparts to the observed dataset, which strengthens the evidence for it.  This is why the most probable model is the one of least entropy.

{\it Undersampled regime.} For simplicity, we began with the well-sampled limit ($\Omega\ll T$), which is common in information theory~\cite{cover1991elements} and statistical mechanics~\cite{ruelle1969statistical}. In these settings, the number of samples $T$ is only a convenient yet fictitious device used to take limits to infinity rather than representing the realistic size of a dataset.  Real data lie in the opposite regime, $\Omega \gg T$, where naively building a histogram fails dramatically. A histogram of $T$ samples can occupy at most $T$ of the $\Omega$ states, so its entropy obeys $\mathcal{S}[q] \le \ln T \ll \ln\Omega \sim \mathcal{S}[P_\mathcal C]$. In this limit of realistic sample sizes, no realizable histogram comes anywhere near the Max Ent model. The largest single multiplicity, $\max_q W(q)\approx T!$, is now exponentially \emph{smaller} than $|\Gamma_\mathcal C|$, so the size of the set of compatible datasets is not set by a single dominant term. Instead, it is spread across the exponentially many sparse histograms that satisfy the constraints.

In the limit $d_\mathcal C \ll T \ll \Omega$, we evaluate $|\Gamma_\mathcal C|$ directly rather than sum over histograms, as in Eq.~\eqref{eq:count_h}. The total number of datasets is $\Omega^T$. The fraction $|\Gamma_\mathcal C|/\Omega^T$ of these that are consistent with the measured constraints---that is, whose empirical mean of $\bm\phi_\mathcal C$ equals $\bm{c}_\mathcal C$---is a large-deviation probability. By Cram\'er's theorem~\cite{touchette2009large}, $|\Gamma_\mathcal C|/\Omega^T = \Pr\nolimits_u\big(\tfrac1T\sum_t \bm{\phi}_\mathcal C(x_t) = \bm{c}_\mathcal C\big) \sim e^{-T \Lambda^*(\bm{c}_\mathcal C)}$, where $\Pr_{u}(\cdot)$ is the probability under the uniform reference measure (see Appendix~\ref{app:finite}). The exponent is the large-deviation rate~\cite{touchette2009large}, which is the Legendre transform $\Lambda^*(\bm{c}) = \sup_{\bm\lambda}[-\bm\lambda\cdot\bm{c} - \ln Z(\bm\lambda)]$, where $Z(\bm\lambda)=\langle e^{-\bm\lambda\cdot\bm\phi_\mathcal C}\rangle_u$. As we show in Appendix~\ref{app:finite}, at the measured constraints $\bm c_\mathcal C$ this rate is the relative entropy of the Max Ent model, $\Lambda^*(\bm{c}_\mathcal C) = D_{\rm KL}(P_\mathcal C\|u) = \ln\Omega - \mathcal{S}[P_\mathcal C]$, which leads to $\tfrac1T\ln|\Gamma_\mathcal C| = \mathcal{S}[P_\mathcal C]$. This is identical to the well-sampled result in Eq.~(\ref{eq:count_h}). The selection rule in Eq.~\eqref{eq:minimax} therefore holds even in the undersampled regime $T \ll \Omega$.

That the same exponent $\mathcal{S}[P_\mathcal C]$ governs the number of compatible datasets in both regimes is not an accident. When $T\gg \Omega$,  the entropy is the log-multiplicity of the single dominant histogram (Eq.~\eqref{eq:count_h}). When $T \ll \Omega$, it is the large-deviation exponent for the empirical means $\bm c_\mathcal C$.  MiniMax Ent is thus indifferent to whether the data sample the space of states densely or sparsely.

In Appendix~\ref{app:finite}, we show that the leading-order correction to the number of compatible datasets can also be estimated from the central limit theorem, yielding
\begin{equation}
\ln|\Gamma_\mathcal C| = T\,\mathcal{S}[P_\mathcal C] - \tfrac{d_\mathcal C}{2}\ln T + \dots.
\label{eq:finite}
\end{equation}
The correction is negligible compared with the leading term when $d_\mathcal C\ln T\ll T$.  Eq.~\eqref{eq:finite}  has consequences for Max Ent modeling in general. The empirically measured averages converge with a sampling error $O(T^{-1/2})$, so what sets the reach of the method is the number of constraints $d_\mathcal C$ relative to the number of samples $T$.

This is worth making explicit, since in many cases, the most natural choice of constraints leads to a number $d_\mathcal C$ that becomes large as the system grows. For example, with $N$ degrees of freedom, constraining \emph{all} pairwise correlations yields $d_\mathcal C = \binom{N}{2}\approx N^2/2$, which therefore calls for $T \gg N^2$ samples. Many problems of interest sit near or beyond this limit: for protein families~\cite{cocco2018inverse}, single-cell chromatin structure~\cite{shi2023maximum}, and large-scale neural recordings~\cite{meshulam2025statistical}, the number of pairwise correlations is comparable to the number of samples. Regularizing the Lagrange multipliers~\cite{cocco2018inverse} is a widely used response, one that trades exact agreement with the measured averages for stability. A complementary route, which keeps the constraints exact, is to retain only a small number of \emph{optimal} constraints, those specified by MiniMax Ent~\cite{lynn2025exactly, lynn2025exact}.

{\it Continuous constraints.} The MiniMax Ent principle derived here is not restricted to a discrete list of constraints. Consider a differentiable family of features $\phi(x;\bm\alpha)$ parameterized by $\bm\alpha$. As before, the average value  is evaluated from data, $c_{\bm\alpha} = \langle\phi(x;\bm\alpha)\rangle_{\rm data}$. For each set of parameters $\bm\alpha$, Max Ent determines the model $P_{\bm\alpha}(x) \propto \exp (-\lambda_{\bm\alpha} \phi(x;\bm\alpha))$, where the Lagrange multiplier $\lambda_{\bm\alpha}$ is computed so the model matches the measured constraint,
\begin{equation}
\langle\phi(x;\bm\alpha)\rangle_{P_{\bm\alpha}} = \langle\phi(x;\bm\alpha)\rangle_{\rm data}.
\label{eq:moments}
\end{equation}
Minimizing the number of compatible datasets $|\Gamma_{\bm\alpha}| \sim e^{T\mathcal{S}[P_{\bm\alpha}]}$ over $\bm\alpha$ adds a second condition. Since $\partial_{\bm\alpha}\mathcal{S}[P_{\bm\alpha}] = -\lambda_{\bm\alpha}(\langle\partial_{\bm\alpha}\phi\rangle_{P_{\bm\alpha}} - \langle\partial_{\bm\alpha}\phi\rangle_{\rm data})$ and $\lambda_{\bm\alpha}\neq0$ for any informative constraint, the optimum requires the \emph{derivatives} of the features to match as well as the features themselves~\cite{miotto2025new},
\begin{equation}
\langle\partial_{\bm\alpha}\phi\rangle_{P_{\bm\alpha}} = \langle\partial_{\bm\alpha}\phi\rangle_{\rm data}.
\label{eq:dmoments}
\end{equation}
The MiniMax Ent model thus reproduces both the feature in Eq.~\eqref{eq:moments} and its derivatives in Eq.~\eqref{eq:dmoments}. The same argument can be extended to multiple features, defined by a vector-valued function $\bm{\phi}(x;\bm \alpha)$.

{\it Minimal example.} We illustrate the principle with two constraints whose compatible sets can be counted exactly (Appendix~\ref{app:illustration}). Consider $N$ binary spins $\sigma_i\in\{\pm1\}$, so that $\Omega=2^N$, and $T\ll\Omega$ sampled configurations. Model~1 constrains the mean magnetization per spin $c_1=\langle M\rangle/N$, with $M=\sum_i\sigma_i$, and yields independent spins. Model~2 constrains the second moment $c_2=\langle M^2\rangle/N^2$ and yields the Curie--Weiss model, an Ising model with uniform all-to-all couplings. Both carry a single constraint, $d_1=d_2=1$. Fixing $c_1$ fixes the number of up-spins among all $NT$ spins of the dataset, so
\begin{equation}
|\Gamma_1|=\binom{NT}{NT(1+c_1)/2}.
\label{eq:T1}
\end{equation}
Fixing $c_2$ gives (Appendix~\ref{app:illustration})
\begin{equation}
|\Gamma_2|=\big[a^{N^2Tc_2}\big]\,G(a)^T,
\label{eq:T2}
\end{equation}
where $G(a)=\sum_M\binom{N}{(N+M)/2}\,a^{M^2}$ and $a$ is a counting variable.

\begin{figure}
\centering
\includegraphics[width = \columnwidth]{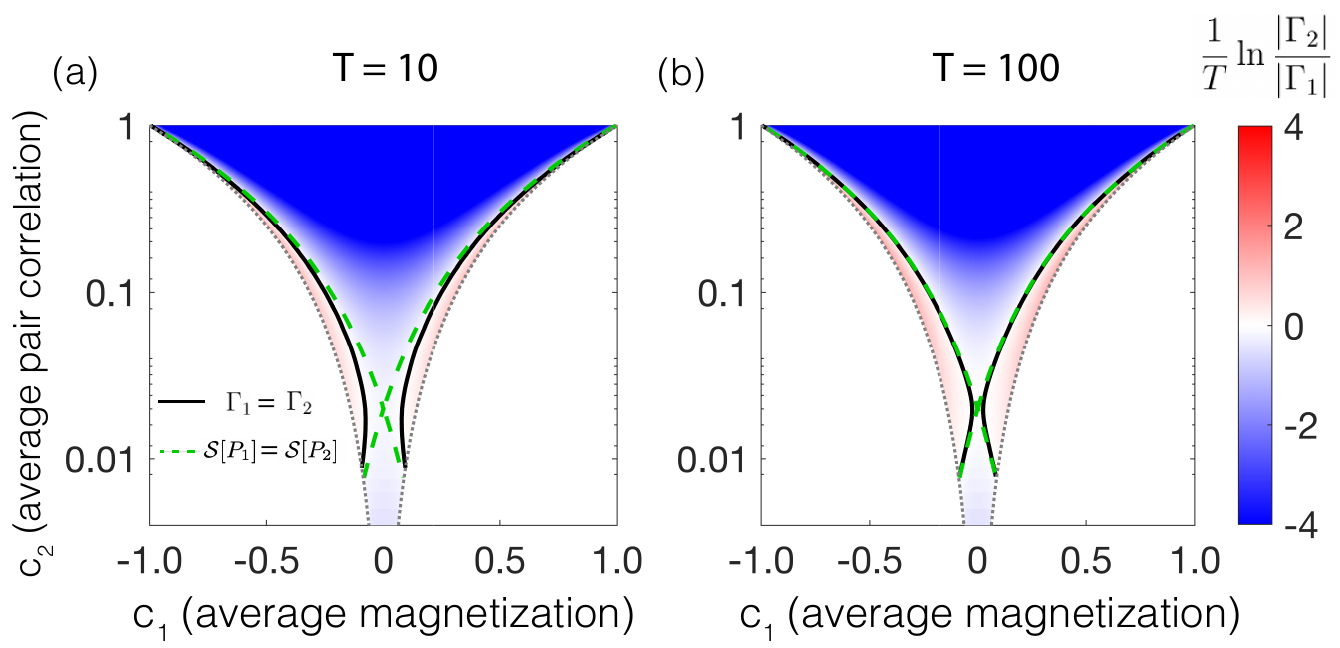}
\caption{Minimal example of MiniMax Ent. System of $N = 50$ spins with $T = 10$ (a) and $T = 100$ (b) samples, such that $\Omega = 2^{50}\gg T$. Color: Normalized log-ratios of the number of compatible datasets $\tfrac1T(\ln|\Gamma_2| - \ln|\Gamma_1|)$ as functions of the constraints $c_1$ and $c_2$ computed using Eqs.~\eqref{eq:T1}--\eqref{eq:T2}. Red selects the independent spin model $P_1$, blue selects the Curie--Weiss model $P_2$. Black lines: crossover between optimal models, defined by $|\Gamma_1| = |\Gamma_2|$. Green dashed lines: entropy crossover $\mathcal{S}[P_1] = \mathcal{S}[P_2]$. Dotted lines: feasibility boundary $c_2 = c_1^2$. The crossover in dataset counts (black) depends on the number of samples $T$, while the entropy crossover (green) does not. As $T$ grows from (a) to (b), the two crossovers become indistinguishable.}
\label{fig:ising}
\end{figure}

Figure~\ref{fig:ising} shows the resulting lookup table for $N=50$. Since $c_2\ge c_1^2$, the data lie inside the parabola $c_2=c_1^2$. Near the parabola, correlations are weak and the independent model admits fewer compatible datasets. As $c_2$ grows at fixed $c_1$, the Curie--Weiss model takes over. The central point of the figure is how quickly the dataset count reduces to the entropy. At $T=10$ the decision boundary $|\Gamma_1|=|\Gamma_2|$ (black) is still visibly separate from the entropy crossover $\mathcal S[P_1]=\mathcal S[P_2]$ (green). By $T=100$ the two are indistinguishable. This convergence happens deep in the undersampled regime. With $\Omega=2^{50}\approx10^{15}$ states, $T=100$ samples cover a vanishing fraction of the state space, yet, as shown above, the minimum-entropy rule holds.

{\it Large-scale neural activity.} We also demonstrate the MiniMax Ent principle in recordings of large-scale neural activity. Consider $N = 10^3$ neurons in the hippocampus of a mouse, recorded in previous experiments as the mouse runs along a virtual track, with $T = 7\times 10^4$ samples of collective activity~\cite{gauthier2018dedicated}. As in the example above, the states are binary vectors $\bm{\sigma} = \{\sigma_i\}$, where $\sigma_i$ represents the activity ($\sigma_i = 1$) or silence ($\sigma_i = -1$) of neuron $i$ within a sample. If we constrain the $N$ averages $\langle \sigma_i\rangle$, then Max Ent leads to a model of independent neurons $P_\text{ind}(\bm{\sigma}) \propto \exp(\sum_i h_i \sigma_i)$ with Lagrange multipliers $h_i$. In addition, if we constrain all of the pairwise correlations between neurons, we arrive at $d_\mathcal C \sim 10^6$ separate constraints, larger than the number of samples.

Instead, we focus on a subset of pairwise correlations whose topology forms a tree $\mathcal{T}$; that is, a network without loops~\cite{lynn2025exact, lynn2025exactly}. Specifically, for each pair of neurons $(ij)$ in the tree $\mathcal{T}$, we constrain the correlation $\langle \sigma_i\sigma_j\rangle$, yielding a Max Ent model $P_\mathcal{T}(\bm{\sigma}) \propto \exp(\sum_i h_i \sigma_i + \sum_{(ij) \in \mathcal{T}} J_{ij}\sigma_i\sigma_j)$. There exist efficient algorithms for computing the multipliers $h_i$ and $J_{ij}$~\cite{lynn2025exact, lynn2025exactly, nguyen2017inverse}. However, for $N$ neurons there are $N^{N-2}$ different trees, each of which yields a different set of constraints and thus a different Max Ent model. To identify the optimal set of constraints, we note that the entropy of $P_\mathcal{T}$ reduces to $\mathcal{S}[P_\mathcal{T}] = \mathcal{S}[P_\text{ind}] - \sum_{(ij) \in \mathcal{T}} I(\sigma_i;\sigma_j)$, where $I(\sigma_i;\sigma_j)$ is the mutual information between neurons $i$ and $j$. Thus, the optimal tree, which minimizes the entropy, is the one with the largest combined mutual information $\sum_{(ij) \in \mathcal{T}} I(\sigma_i;\sigma_j)$, which can be identified using efficient maximum spanning tree algorithms~\cite{lynn2025exact, lynn2025exactly}.

\begin{figure}
\centering
\includegraphics[width = \columnwidth]{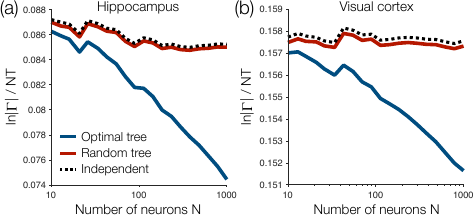}
\caption{Model selection in large populations of neurons. (a) Logarithm of the number of datasets $|\Gamma|$ consistent with different constraints, normalized by the number of samples $T = 7\times 10^4$ and neurons $N$, as a function of $N$. Activity is recorded from the hippocampus of a mouse as it runs around a virtual track~\cite{gauthier2018dedicated}, and subpopulations of a given size $N$ are selected at random. Lines represent the optimal tree of pairwise correlations that minimizes the entropy of the maximum entropy model (blue), random trees (red), and independent neurons (dashed), averaged over 100 subpopulations for each size $N$. (b) Same as panel (a), but for $T = 5\times 10^3$ samples of activity recorded from the visual cortex of a mouse as it views natural images~\cite{stringer2019high}. In both panels, since $T \gg 1$, following Eq.~(\ref{eq:finite}) we approximate $\ln |\Gamma|/T$ using the entropy of the maximum entropy model.}
\label{fig:trees}
\end{figure}

For the independent model, as we increase the number of neurons, we see that the logarithm of the number of consistent datasets $\ln|\Gamma_\text{ind}|$ normalized by $N$ and $T$ remains roughly constant (Fig.~\ref{fig:trees}(a)). This follows from the fact that the independent entropy is extensive, $\mathcal{S}[P_\text{ind}] \propto N$. If we select random subsets of correlations to constrain in the model, because most correlations are weak, we find that the number of consistent datasets decreases only slightly. By contrast, if we constrain the optimal tree of correlations, which minimizes the entropy $\mathcal{S}[P_\mathcal{T}]$, we obtain a considerable reduction in the number of consistent datasets; moreover, this reduction increases with the number of neurons (Fig.~\ref{fig:trees}(a)).

We perform the same analysis on $N = 10^3$ neurons in the visual cortex of a mouse~\cite{stringer2019high}. Just as in the hippocampus, we find that the number of datasets consistent with the independent model and random sets of correlations (once properly normalized) remains nearly constant as $N$ increases. Meanwhile, as the population grows, the optimal correlations provide increasingly strong constraints on the number of datasets. In this way, the MiniMax Ent principle identifies the features of the system that maximize the probability of the data.

Figure~\ref{fig:trees} also quantifies how much more slowly the number of compatible datasets grows under the optimal model. In the hippocampus at $N=10^3$, $\ln|\Gamma|$ grows by about $0.075$ nats per neuron and per sample for the optimal tree, compared with $0.085$ for random trees. Each additional sample therefore makes the observed data about $e^{N\Delta s}$ times more probable under the optimal tree than under a random one, where $\Delta s$ is the per-neuron difference. This factor is only about $1.4$ for $N=10^2$ but rises to about $4\times10^4$ for $N=10^3$, because the per-neuron advantage of the optimal tree itself grows with the size of the population. These numbers describe rates of growth rather than exact counts.

{\it Conclusions.} The derivation presented here can be generalized in several ways. First, the uniform reference $u$ over samples, which establishes the correspondence between counts and probabilities (Eq.~\eqref{eq:like}), can be replaced by any prior measure $p^0$. The entropy $\mathcal{S}$ is then replaced by the negative relative entropy $-D_{\rm KL}(P_\mathcal C\|p^0)$: the inner optimization projects onto the chosen null $p^0$ rather than the uniform measure, and the outer optimization selects the distribution whose projection lies farthest from $p^0$. Second, the constraints need not be imposed exactly. The measured value $\bm{c}_\mathcal C$ carries a sampling error of order $T^{-1/2}$, so the sharp compatible set $\Gamma_\mathcal C$ may be relaxed to a tolerance band of that width. This leaves the leading exponent $T\mathcal{S}[P_\mathcal C]$ (Eq.~\eqref{eq:finite}) unchanged and only widens the ambiguous zone of the decision near a crossover, which itself narrows as $T^{-1/2}$. Third, the data need not be independent. When a dataset is a single long trajectory of a stochastic process, the inner entropy maximization should follow instead from the trajectory-level counting of compatible sequences, which returns the Max Ent model from the empirical distribution of transitions~\cite{ghosh2020maximum,dixit2018perspective,presse2013principles}. The single-configuration entropy $\mathcal{S}[P_\mathcal C]$ is then replaced by an entropy rate of the process, and the same minimization selects the process of least entropy rate.  We leave these directions to future work.

Among the strategies for choosing which constraints a Max Ent model should carry, MiniMax Ent is thus distinguished as the one that follows from a single principle: maximizing the probability of the observed data.

\appendix

\section{Large-deviation rate and finite-size correction for $|\Gamma_{\mathcal C}|$}
\label{app:finite}
The main text uses two facts about the large-deviation count: that its rate is the relative entropy $\Lambda^*(\bm c_{\mathcal C})=D_{\rm KL}(P_{\mathcal C}\|u)$, and that its next term is the finite-size correction of Eq.~\eqref{eq:finite}. We derive them in turn. Throughout, the count is the total number of datasets times the fraction, drawn uniformly, that reproduce the measured mean, $|\Gamma_{\mathcal C}|=\Omega^T\,\Pr\nolimits_u[\bar{\bm\phi}=\bm c_{\mathcal C}]$, with $\bar{\bm\phi}\equiv\tfrac1T\sum_t\bm\phi_{\mathcal C}(x_t)$.

\subsection{The rate function}
Cram\'er's theorem gives the rate of this fraction as a Legendre transform~\cite{touchette2009large}. The rate function evaluated at $\bm c_{\mathcal C}$ is $\Lambda^*(\bm c_{\mathcal C})=\sup_{\bm\lambda}[-\bm\lambda\cdot\bm c_{\mathcal C}-\ln Z(\bm\lambda)]$, with $Z(\bm\lambda)=\sum_x u(x)\,e^{-\bm\lambda\cdot\bm\phi_{\mathcal C}(x)}$. Introduce the exponential family $P_{\bm\lambda}(x)=u(x)\,e^{-\bm\lambda\cdot\bm\phi_{\mathcal C}(x)}/Z(\bm\lambda)$, that is, the Max Ent distribution. The stationary point of the bracket satisfies $\langle\bm\phi_{\mathcal C}\rangle_{P_{\bm\lambda}}=\bm c_{\mathcal C}$, so the supremum is reached at the multiplier $\bm\lambda_{\mathcal C}$ for the Max Ent model whose mean equals $\bm c_{\mathcal C}$. Evaluating the bracket there, with $\ln P_{\mathcal C}(x)=-\bm\lambda_{\mathcal C}\cdot\bm\phi_{\mathcal C}(x)-\ln Z(\bm\lambda_{\mathcal C})+\ln u(x)$, gives $\Lambda^*(\bm c_{\mathcal C})=-\bm\lambda_{\mathcal C}\cdot\bm c_{\mathcal C}-\ln Z(\bm\lambda_{\mathcal C})=\sum_x P_{\mathcal C}(x)\ln[P_{\mathcal C}(x)/u(x)]=D_{\rm KL}(P_{\mathcal C}\|u)$, the relative entropy from the reference to the Max Ent model. For the uniform $u=1/\Omega$ this is $\ln\Omega-\mathcal{S}[P_{\mathcal C}]$, so the factor $\Omega^T$ cancels the $\ln\Omega$ and leaves $\tfrac1T\ln|\Gamma_{\mathcal C}|=\mathcal{S}[P_{\mathcal C}]$, the leading result quoted in the main text.

\subsection{The finite-size prefactor}
In order to find the prefactor, we reweight the uniform draw to $P_{\mathcal C}$: we write $u(x)=P_{\mathcal C}(x)\,Z(\bm\lambda_{\mathcal C})\,e^{\bm\lambda_{\mathcal C}\cdot\bm\phi_{\mathcal C}(x)}$; multiplying over the $T$ configurations of a dataset in $\Gamma_{\mathcal C}$, where $\sum_t\bm\phi_{\mathcal C}(x_t)=T\bm c_{\mathcal C}$ makes the exponent common to all, and summing over such datasets gives $\Pr\nolimits_u[\bar{\bm\phi}=\bm c_{\mathcal C}]=e^{-T \Lambda^*(\bm c_{\mathcal C})}\,\Pr\nolimits_{P_{\mathcal C}}[\bar{\bm\phi}=\bm c_{\mathcal C}]$, since $\bm\lambda_{\mathcal C}\cdot\bm c_{\mathcal C}+\ln Z=-\Lambda^*(\bm c_{\mathcal C})$.

Under the uniform reference measure, the mean sits at $\langle\bm\phi_{\mathcal C}\rangle_u$, so reaching $\bm c_{\mathcal C}$ is a rare event carrying the rate $e^{-T \Lambda^*(\bm c_{\mathcal C})}$. However, under $P_{\mathcal C}$ the mean sits at $\bm c_{\mathcal C}$ by construction, so $\Pr\nolimits_{P_{\mathcal C}}[\bar{\bm\phi}=\bm c_{\mathcal C}]$ is the ordinary chance that an average of $T$ independent draws lands on its own center, a quantity that can be estimated using the central limit theorem. The $T$ vectors $\bm\phi_{\mathcal C}(x_t)$ are independent under $P_{\mathcal C}$ with mean $\bm c_{\mathcal C}$ and covariance $\Sigma_{\mathcal C}=\mathrm{Cov}_{P_{\mathcal C}}(\bm\phi_{\mathcal C})$, so $\bar{\bm\phi}$ is close to a Gaussian of mean $\bm c_{\mathcal C}$ and covariance $\Sigma_{\mathcal C}/T$. Since the average runs over $T$ samples, its attainable values form a grid of spacing of order $1/T$ in each of the $d_{\mathcal C}$ directions, one cell having volume $v/T^{d_{\mathcal C}}$ for a constant $v$ set by the features. The chance of the single grid point at the center is the Gaussian height times the cell volume, $\Pr\nolimits_{P_{\mathcal C}}[\bar{\bm\phi}=\bm c_{\mathcal C}]\approx[(2\pi)^{d_{\mathcal C}}\det(\Sigma_{\mathcal C}/T)]^{-1/2}\,v\,T^{-d_{\mathcal C}}=v\,[(2\pi)^{d_{\mathcal C}}\det\Sigma_{\mathcal C}]^{-1/2}\,T^{-d_{\mathcal C}/2}$. The Gaussian height carries $T^{d_{\mathcal C}/2}$ and the cell carries $T^{-d_{\mathcal C}}$; their product is $T^{-d_{\mathcal C}/2}$, one factor of $T^{-1/2}$ for each constraint that must be met exactly. With $\Omega^T e^{-T \Lambda^*(\bm c_{\mathcal C})}=e^{T\mathcal{S}[P_{\mathcal C}]}$, we obtain $\ln|\Gamma_{\mathcal C}|=T\mathcal{S}[P_{\mathcal C}]-\tfrac{d_{\mathcal C}}{2}\ln T+\dots$, which is Eq.~\eqref{eq:finite}. The covariance that sets the prefactor is $\Sigma_{\mathcal C}$, taken in the model $P_{\mathcal C}$ rather than in the reference, because the datasets that dominate the count are those typical of $P_{\mathcal C}$.

\section{Detailed treatment of the minimal example}
\label{app:illustration}

This appendix works through the minimal example of the main text in full.

\subsection{Setup}
Let $\sigma_i\in\{\pm1\}$, $i=1,\dots,N$, so the state space has $\Omega=2^N$ configurations. Both models see a configuration $x\equiv\bm\sigma=(\sigma_1,\dots,\sigma_N)$ only through its magnetization $M(x)=\sum_i\sigma_i\in\{-N,-N+2,\dots,N\}$. The number of configurations at a given magnetization is $g(M)=\binom{N}{(N+M)/2}$, with $\sum_M g(M)=2^N$.
A dataset is an ordered sequence of $T$ configurations $D^T=(x_1,\dots,x_T)$, and there are $\Omega^T=2^{NT}$ of them in all. From the data we read the mean magnetization per spin $c_1=\tfrac{1}{NT}\sum_t M(x_t)$ and the second moment $c_2=\tfrac{1}{N^2T}\sum_t M(x_t)^2$. Model~1 constrains $c_1$, Model~2 constrains $c_2$, and in each case $|\Gamma_{\mathcal C}|$ counts the datasets that reproduce the measured value.

\subsection{The independent spin magnetization model}
Fixing $c_1$ fixes the total magnetization of the dataset, $\sum_t M(x_t)=NTc_1$. Written spin by spin, $\sum_{t=1}^T M(x_t)=\sum_{t=1}^T\sum_{i=1}^N \sigma_{t,i}$, the constraint touches the $NT$ spins of the dataset only through their sum. If $K$ of these $NT$ spins point up, the total is $K-(NT-K)=2K-NT$, so $NTc_1=2K-NT$ and $K=NT(1+c_1)/2$.
Beyond this total, the dataset is unconstrained: any placement of $K$ up-spins among the $NT$ slots yields a valid dataset with the same $c_1$, and distinct placements give distinct datasets. Hence the count is a single binomial coefficient, $|\Gamma_1|=\binom{NT}{K}=\binom{NT}{NT(1+c_1)/2}$, reproducing \eqref{eq:T1}. The mean constraint is special in this way: it pools all $NT$ spins together and records only how many point up, never how they are partitioned into configurations.

\subsection{The Curie--Weiss pairwise coupling model}
Fixing $c_2$ imposes $\sum_t M(x_t)^2=N^2Tc_2$, or equivalently a value for the total pairwise coupling, since $\sum_{i\ne j}\sigma_i\sigma_j=M^2-N$. This constraint is quadratic in each configuration and does not reduce to a headcount, so we count in two stages.

First, fix the sequence of per-sample magnetizations $(M_1,\dots,M_T)$ with $M_t=M(x_t)$. The sequence is compatible with the constraint only when $\sum_t M_t^2=N^2Tc_2$. Given it, slot $t$ may be filled by any of the $g(M_t)$ configurations of magnetization $M_t$, independently across slots, so the sequence is realized by $\prod_t g(M_t)$ datasets. Summing over every compatible sequence,
\begin{equation}
|\Gamma_2|=\sum_{\substack{(M_1,\dots,M_T)\\ \sum_t M_t^2=N^2Tc_2}}\ \prod_{t=1}^T g(M_t).
\label{eq:app-T2sum}
\end{equation}

A standard trick using generating functions evaluates this constrained sum. Let a formal variable $a$ track the running value of $M^2$, and define the single-configuration polynomial $G(a)=\sum_M g(M)\,a^{M^2}=\sum_{x} a^{M(x)^2}$, where the second form shows that $G$ is a sum over all $\Omega$ configurations, each contributing $a$ raised to its own $M^2$. Raising $G$ to the $T$th power expands into one term per ordered sequence of $T$ configurations, $G(a)^T=\sum_{(x_1,\dots,x_T)} a^{\sum_t M(x_t)^2}=\sum_{R\ge0}\big[\sum_{(M_1,\dots,M_T):\,\sum_t M_t^2=R}\prod_t g(M_t)\big]a^{R}$.
The coefficient of $a^R$ is the number of datasets whose squared magnetizations sum to $R$. Setting $R=N^2Tc_2$ picks out \eqref{eq:app-T2sum}, $|\Gamma_2|=[a^{N^2Tc_2}]\,G(a)^T$, which is \eqref{eq:T2}. The reason the generating function does the accounting is that multiplying two polynomials convolves their coefficient arrays, and a convolution sums over every way of splitting a total exponent between the two factors, weighting each split by the factors' coefficients. Each multiplication by $G$ thus appends one configuration to the dataset, sums the weight $g(M)$ over that configuration's possible magnetization, and adds its $M^2$ to the running total. After $T$ multiplications the array holds, at index $R$, the number of $T$-configuration datasets with $\sum_t M_t^2=R$. Making this explicit, let $A_t(R)$ denote the coefficient of $a^R$ in $G(a)^t$, the weighted number of length-$t$ datasets with $\sum_{s=1}^{t} M_s^2=R$. The identity $G^t=G^{t-1}G$ is the recurrence
\begin{equation}
A_t(R)=\sum_M g(M)\,A_{t-1}\!\big(R-M^2\big),\qquad A_0(R)=\delta_{R,0},
\label{eq:app-recurrence}
\end{equation}
which reads directly: the $t$-th configuration takes some magnetization $M$, adding $M^2$ to the running total in $g(M)$ ways, so the first $t-1$ configurations must supply $R-M^2$. Iterating from $A_0$ up to $A_T$ fills the whole array, and $|\Gamma_2|=A_T(N^2Tc_2)$; because the coefficients grow astronomically the iteration is carried out on their logarithms. Written over the $N+1$ magnetizations, $G$ has highest power $a^{N^2}$, so $G^T$ has degree $TN^2$ and the array has length $TN^2+1$; the attainable totals $R$ lie on a sublattice, so many coefficients vanish and the grid of achievable $c_2$ refines as $T$ grows.

\emph{Worked example.} Take $N=2$ and $T=2$. The possible magnetizations are $M\in\{-2,0,2\}$ with $g(\pm2)=1$ and $g(0)=2$, so $G(a)=1\cdot a^{4}+2\cdot a^{0}+1\cdot a^{4}=2+2a^{4}$,
and $G(a)^2=4+8a^4+4a^8$; equivalently the recurrence \eqref{eq:app-recurrence} advances $A_1=(2,0,0,0,2)$ to $A_2=(4,0,0,0,8,0,0,0,4)$ over indices $R=0,\dots,8$. The counts are therefore $|\Gamma_2|=4,\,8,\,4$ at $\sum_t M_t^2=0,4,8$, that is at $c_2=0,\tfrac12,1$. Checking against all $\Omega^T=16$ datasets: the four two-spin configurations split into two with $M^2=4$ ($++$ and $--$) and two with $M^2=0$ ($+-$ and $-+$). Two configurations both at $M^2=0$ give $2\times2=4$ datasets ($c_2=0$); one of each, in either order, gives $2\times(2\times2)=8$ ($c_2=\tfrac12$); both at $M^2=4$ give $2\times2=4$ ($c_2=1$). The totals $4+8+4=16$ account for every dataset.

\subsection{Max Ent models and their entropies}
The inner Max Ent step returns, for each model, the maximum-entropy distribution consistent with the constraint. For Model~1, maximizing $\mathcal{S}[q]=-\sum_x q_x\ln q_x$ subject to $\langle M\rangle=Nc_1$ gives a product of independent, identical spins, $P_1(x)=\prod_{i=1}^N e^{-\lambda_1\sigma_i}/(2\cosh\lambda_1)$ with $c_1=-\tanh\lambda_1$, whose entropy is $N$ copies of the single-spin binary entropy, $\mathcal{S}[P_1]=N\,h((1+c_1)/2)$ with $h(p)=-p\ln p-(1-p)\ln(1-p)$.

For Model~2, the constraint $\langle M^2\rangle=N^2c_2$ yields a distribution that depends on a configuration only through $M$. It is the fully connected Curie--Weiss model, $P_2(x)\propto\exp(-\lambda_2\sum_{i\ne j}\sigma_i\sigma_j)$. Since $\sum_{i\ne j}\sigma_i\sigma_j=M^2-N$, the constant shift cancels in the normalization, leaving $P_2(x)=e^{-\lambda_2 M(x)^2}/Z(\lambda_2)$ with $Z(\lambda_2)=\sum_x e^{-\lambda_2 M(x)^2}=\sum_M g(M)\,e^{-\lambda_2 M^2}=G(e^{-\lambda_2})$. The coupling $\lambda_2$ is set by matching the moment, $-\partial_{\lambda_2}\ln Z(\lambda_2)=\langle M^2\rangle_{P_2}=N^2c_2$. Because $\ln P_2(x)=-\lambda_2 M(x)^2-\ln Z$, the entropy is $\mathcal{S}[P_2]=-\langle\ln P_2\rangle_{P_2}=\ln Z(\lambda_2)+\lambda_2 N^2c_2$.
Both entropies depend on the constraint value alone, not on $T$.

\bibliography{minimax}

\end{document}